 \documentclass[final,5p,times,twocolumn]{elsarticle}

\usepackage{amssymb}
\usepackage{lipsum}
\usepackage{todonotes}
\usepackage{placeins}

\usepackage{xspace}
\usepackage[colorlinks,allcolors=blue]{hyperref}

\newcommand{\MCatNLO}{M\protect\scalebox{0.8}{C}@N\protect\scalebox{0.8}{LO}\xspace}

\newcommand{\MEPSatNLO}{M\protect\scalebox{0.8}{E}P\scalebox{0.8}{S}@N\protect\scalebox{0.8}{LO}\xspace}
\newcommand{\MEPSatLO}{M\protect\scalebox{0.8}{E}P\scalebox{0.8}{S}@L\protect\scalebox{0.8}{O}\xspace}
\newcommand{\POWHEGBOX}{P\protect\scalebox{0.8}{OWHEG}-B\scalebox{0.8}{OX}\xspace}
\newcommand{\CSS}{CSS\protect\scalebox{0.8}{HOWER}\xspace}

\newcommand{\sherpa}{S\scalebox{0.8}{HERPA}\xspace}
\newcommand{\amegic}{A\scalebox{0.8}{MEGIC}\xspace}
\newcommand{\comix}{C\scalebox{0.8}{OMIX}\xspace}
\newcommand{\rivet}{R\scalebox{0.8}{IVET}\xspace}
\newcommand{\nuflux}{N\scalebox{0.8}{U}F\scalebox{0.8}{LUX}\xspace}
\newcommand{\pythia}{P\scalebox{0.8}{YTHIA}\xspace}
\newcommand{\openloops}{O\scalebox{0.8}{PEN}L\scalebox{0.8}{OOPS}\xspace}
\newcommand{\faserv}{F\scalebox{0.8}{ASER}$\nu$\xspace}
\newcommand{\sndlhc}{SND@LHC\xspace}

\newcommand{\fpf}{FPF\xspace}
\newcommand{\zeus}{Z\scalebox{0.8}{EUS}\xspace}
\newcommand{\hera}{H\scalebox{0.8}{ERA}\xspace}
\newcommand{\lhapdf}{L\scalebox{0.8}{HAPDF}\xspace}
\newcommand{\icecube}{I\scalebox{0.8}{CE}C\scalebox{0.8}{UBE}\xspace}

\newcommand{\alphaS}{\ensuremath{\alpha_{\rm s}}}

\journal{Physics Letters B}

\makeatletter
\def\ps@pprintTitle{%
  \def\@oddhead{\hfill\footnotesize IPPP/26/92, CERN-TH-2026-327, MCNET-26-39}%
  \let\@evenhead\@oddhead
  \let\@evenfoot\@oddfoot}
\makeatother

\begin{document}

\begin{frontmatter}

\title{Heavy charm quark production in deep-inelastic scattering of atmospheric neutrinos}

\author[first]{Frank Krauss}
\affiliation[first]{organization={Institute for Particle Physics Phenomenology, Durham University},
            city={Durham},
            postcode={DH1 3LE}, 
            country={UK}}

\author[second]{Daniel Reichelt}
\affiliation[second]{organization={Theoretical Physics Department, CERN},
            city={Geneva},
            postcode={CH-1211}, 
            country={Switzerland}}

\begin{abstract}
We apply state-of-the-art event generation for collider physics to the fixed-target scattering of atmospheric neutrinos at the \icecube experiment.
Using fluxes from \nuflux interfaced to the \sherpa event generator allows us to apply next-to-leading order calculations matched to parton showers and consistent merging of matrix elements with higher parton multiplicities to the production of charm quarks at \icecube, treating the charm quarks as fully massive. 
We validate our setup by comparing our results with neutral-current charm production data from \hera. 
We implement different models for the partonic structure of oxygen nuclei and water molecules, combining free proton and nuclear parton distribution functions.
The light parton spectra are stable under these variations, while the charm spectra depend strongly on the choice, in opposite directions for neutrinos and anti-neutrinos.
We find that merging is required for an accurate description of the cross section at small Bjorken $x$.
We also find that the energy distribution per particle species in the simulation depends strongly on the hadronisation model, while perturbative accuracy does not appear to be a limiting factor.
This motivates including different hadronisation models as a systematic uncertainty in neutrino measurements that rely on this distribution.
\end{abstract}


\end{frontmatter}




\section{Introduction}
\label{sec:intro}

Reliable predictions for neutrino--nucleon deep-inelastic scattering (DIS) are essential for interpreting data from high-energy neutrino telescopes such as \icecube~\cite{IceCube:2017crosssection}, KM3NeT \cite{KM3Net:2016zxf}, Baikal-GVD \cite{Baikal-GVD:2022fis} and the future IceCube-Gen2 \cite{IceCube-Gen2:2020qha}.
While the inclusive charged-current (CC) cross section is known to high perturbative accuracy~\cite{CooperSarkar:2011,Bertone:2018dse,Xie:2023}, the data also depend on the composition of the hadronic final state.
There, CC charm production plays a special role, since it senstively probes the strange-quark and, at small $x$, the gluon parton distribution functions (pdfs).
A correct treatment of this process requires a consistent treatment of the charm-quark mass.
Furthermore, the semileptonic decays of charm hadrons produce muons that alter the event topology, from the dimuon signatures used to constrain strangeness~\cite{NuTeV:dimuon,CCFR:dimuon,NOMAD:dimuon,CHORUS:dimuon}, to the energy split between cascades and tracks, and double-cascade events that resemble $\nu_\tau$ interactions.
Together, this calls for fully exclusive simulations of the production, fragmentation and decay of charm hadrons, for example in~\cite{Gauld:2019}.

The simulation of hadronic final states in DIS has advanced considerably in recent years. 
Multijet merging at leading order (LO) in \sherpa was validated against \hera data more than a decade ago~\cite{Carli:2010cg}.
Around the same time, next-to-leading order (NLO) matching to parton showers was developed in \sherpa~\cite{Hoche:2010pf} and Herwig~\cite{DErrico:2011DIS}.
This was followed by next-to-next-to-leading order (NNLO) QCD predictions matched to parton showers~\cite{Hoche:2018DIS}.
More recently, NLO matching has been implemented in \POWHEGBOX~\cite{Banfi:2024DIS}, including massive final state quarks~\cite{Buonocore:2024DIS} and high-energy neutrino scattering~\cite{FerrarioRavasio:2025NeutrinoDIS}. 
\pythia offers a dipole-recoil shower for DIS~\cite{Cabouat:2017DIS}, LO multijet merging~\cite{Helenius:2025DIS} and recently NLO matching for neutral-current (NC) DIS~\cite{Helenius:2026odp}.
\sherpa now provides multijet merging at NLO (\MEPSatNLO) for both NC and CC DIS~\cite{Knobbe:2023ehi,Meinzinger:2025pam}.
However, how heavy-quark mass effects and hadronisation shape charm-hadron observables at neutrino-telescope energies has not yet been assessed systematically.

In this work we aim to close this gap by studying CC charm production with \sherpa~\cite{Sherpa:2024mfk}, matching NLO QCD calculations with massive charm quarks in the $n_f=3$ flavour-number scheme to the \CSS~\cite{Schumann:2007mg} through the \MCatNLO method~\cite{Frixione:2002ik,Hoeche:2011fd}, and further merging final states of different jet multiplicities at NLO with the \MEPSatNLO method~\cite{Hoeche:2012yf,Gehrmann:2012yg}.
Events are hadronised with \sherpa's cluster model~\cite{Winter:2003tt,Chahal:2022rid} or, alternatively, with the Lund string model~\cite{Andersson:1983ia} of \pythia~8~\cite{Bierlich:2022pfr,Bierlich:2022Pythia-r8.3}, provided through an interface to the same parton-level events in \sherpa.
Both hadronisation models have been tuned to LEP data in~\cite{Iskauskas:2026rxi}.
This allows us to quantify the non-perturbative uncertainty and model dependence of the composition of the hadronic final state. 

We first validate our predictions against charm production data from the \hera experiments \zeus and H1.
Precise measurements with public data and analyses in \rivet are currently restricted to NC charm production, so this validation largely tests the non-perturbative components and decays in \sherpa, as well as the universal QCD aspects that factorise from the hard process in the infrared limit.
We then turn to neutrino scattering on nuclear targets, examining charm-production spectra and their perturbative accuracy, the impact of nuclear pdfs~\cite{Eskola:2021nhw} for the oxygen nuclei that dominate the target mass of ice, and the distribution of energy among the different particle species in the hadronic final state.

Section~\ref{sec:evgen} describes the theoretical framework and simulation setup, Section~\ref{sec:valid} the validation against \hera data, and Section~\ref{sec:icecube} our predictions for high-energy neutrino scattering, including hadronisation and nuclear-pdf effects.
Section~\ref{sec:summary} summarises our conclusions.

\section{Event generation with \sherpa}
\label{sec:evgen}
We use the \sherpa 3~\cite{Sherpa:2024mfk} event generator to simulate neutrino-induced DIS off a nuclear target.
Our implementation is based on \sherpa 3.0, and novel features developed for the analysis here will be included in future versions.
\sherpa provides matrix elements at tree level through the internal generators \amegic \cite{Krauss:2001iv} and \comix \cite{Gleisberg:2008fv}.
Virtual corrections for the DIS process, including massive final state quarks, are obtained from \openloops \cite{Buccioni:2019sur} based on \cite{Denner:2016kdg,vanHameren:2010cp}.
We use \sherpa's default \CSS \cite{Schumann:2007mg} based on Catani-Seymour dipoles \cite{Catani:1996vz}.
The shower can be matched to NLO matrix elements using the \MCatNLO \cite{Frixione:2002ik,Hoeche:2011fd} method.
Matrix elements with different multiplicities are combined using the CKKW merging method \cite{Catani:2001cc}.
Events can be hadronised using the cluster hadronisation model \cite{Webber:1983if} as implemented in \sherpa \cite{Winter:2003tt,Chahal:2022rid} or the Lund model using an interface to \pythia 8.307 \cite{Bierlich:2022pfr}.
The events are analysed using \sherpa's interface to \rivet~\cite{Bierlich:2019rhm}.

\subsection{Matching and merging with parton showers}
\label{sec:ps}
The automation of matching and merging for DIS in \sherpa has been presented in~\cite{Carli:2010cg}.
Matching to higher-order matrix elements is achieved through \sherpa's implementation of the \MCatNLO prescription~\cite{Hoeche:2011fd}.
Our setup follows largely the recent applications to NC \cite{Knobbe:2023ehi} and CC \cite{Meinzinger:2025pam} scattering at \hera and the Electron-Ion Collider (EIC) \cite{Accardi:2012qut,AbdulKhalek:2021gbh}.
The renormalisation, factorisation and resummation scales in the DIS process are all set to
\begin{equation}
  \mu_R^2 = \mu_F^2 = \mu^2 = Q^2~.
\end{equation}
We use \sherpa's default electroweak parameters, including a diagonal CKM matrix, and a charm-quark mass of $m_c = 1.42$~GeV.
The use of a diagonal CKM matrix is justified here, since we are mainly interested in illustrating the event generation machinery and assessing the systematics within it.
Merging in the CKKW method is achieved by applying a jet criterion at the matrix-element level and restricting the available phase space for the parton shower.
To maintain the logarithmic accuracy, a backward clustering has to be performed to dress matrix elements with appropriate Sudakov factors and evaluate $\alphaS$ at the correct scale.
The techniques used in this work are known as \MEPSatLO~\cite{Hoeche:2009rj} and \MEPSatNLO~\cite{Hoeche:2012yf,Gehrmann:2012yg}, and we refer to the respective publications for the details of the procedures and subtleties related to the use of NLO matrix elements.
The merging cut for DIS is given by \cite{Carli:2010cg,Knobbe:2023ehi}
\begin{equation}
  Q_{\rm cut} = \frac{\bar{Q}_{\rm cut}}{\sqrt{1+\bar{Q}_{\rm cut}^2/Q^2}}~,
\end{equation}
where we choose $\bar{Q}_{\rm cut} = 5$~GeV.
In the \hera setup, we include matrix elements with up to five final state particles, corresponding to up to three additional jets for light parton production and up to two for heavy-quark production.
We treat charm (and bottom) quarks as massive particles and evaluate all matrix elements in a 3-flavour scheme where only up, down and strange quarks are treated as massless constituents of nuclei.
Charm quarks hence appear only in the final state, and we can make use of the dipole subtraction with massive quarks~\cite{Catani:2002hc} that is automated in \sherpa.
For scattering off free protons in the \hera setup, see Sec.~\ref{sec:valid}, we use the \texttt{NNPDF30\_nnlo\_as\_0118\_nf\_3} pdf set through \sherpa's \lhapdf~\cite{Buckley:2014ana} interface.
The value and running of the strong coupling are set consistently with the pdf in \sherpa.

\subsection{Neutrino spectra and nuclear targets}
\label{sec:nuspec}
We use the \nuflux package \cite{icecube_collaboration_2023_8180337} to calculate the energy spectrum of atmospheric neutrinos and directly interface this code with \sherpa, making it available as a beam spectrum.
Alternatively, we implement the option to interpolate a given histogram of neutrino energies and use that as a spectrum.
In this way, our results could straightforwardly be extended to experiments such as \faserv \cite{Feng:2017uoz, FASER:2019dxq, FASER:2022hcn}, \sndlhc \cite{SNDLHC:2022ihg} or a future Forward Physics Facility (\fpf) \cite{FPF:2025bor, FPFWorkingGroups:2025rsc, Feng:2022inv, Anchordoqui:2021ghd, Adhikary:2024nlv} using neutrino spectra from Large Hadron Collider (LHC) collisions as calculated, for example, in \cite{Kling:2021gos, FASER:2024ykc}.
See \cite{Hernandez-Sainz:2026rxc} for a recent overview of simulation tools for those experiments.
In principle, any of the models in \nuflux are supported.
For the study presented later, we use the conventional flux based on \cite{Honda:2006qj}.

Our goal is to model the scattering of neutrinos off nuclei in the ice within the \icecube detector area \cite{IceCube:2016zyt}.
Each water molecule contains 8 neutrons and 10 protons, with 2 protons being effectively free and the others bound together with the neutrons in an oxygen nucleus.
We implement three versions to model the oxygen component:
\begin{enumerate}
\item[a)] Free nucleons.
Nuclear effects are neglected.
A proton or neutron is chosen at random with ratio $1:1$, or in general $Z:(A-Z)$.
The internal structure of the nucleons is modelled by the \texttt{NNPDF30\_nnlo\_as\_0118} pdf \cite{NNPDF:2014otw} for protons, and its isospin-swapped version for neutrons.
\item[b)] nCTEQ-style.
The nCTEQ nuclear pdfs provide a pdf for a proton inside an oxygen nucleus.
We again choose at random between proton and neutron, and use the \texttt{nCTEQ15HQ\_16\_8} pdf set \cite{Duwentaster:2022kpv} for protons, and the isospin-symmetry derived set for neutrons.
\item[c)] EPPS-style.
The EPPS nuclear pdfs are provided as the average pdf for a nucleon inside the nucleus.
For book-keeping purposes, we still choose between a proton and a neutron target at random for each event, but the internal structure is in either case given by the averaged \texttt{EPPS21nlo\_CT18Anlo\_O16} set \cite{Eskola:2021nhw,Hou:2019efy}.
\end{enumerate}
The two additional protons are always modelled as free protons, and we use the \texttt{NNPDF30\_nnlo\_as\_0118} pdf set for them.
Note that this means option a) corresponds to modelling the whole water molecule as a collection of free protons and neutrons with ratio 10:8.
Since the nuclear pdfs are only available in the 5-flavour scheme, we use $n_f=5$ pdf sets for all components of the water molecule, including the free nucleons, for consistency.
Charm quarks are still treated as massive, and at the order considered here charm production proceeds through an incoming strange quark, such that the choice of flavour scheme only affects the normalisation of the light-flavour pdfs.
Unless stated otherwise, we use option c) with the \texttt{EPPS21nlo\_CT18Anlo\_O16} set as our default.
Beyond the modification of the pdfs, we neglect any nuclear effects on the final state, such as the treatment of the nuclear remnant or rescattering effects, and comment on these in Sec.~\ref{sec:summary}.
We note that we have also made a number of technical improvements regarding the implementation of fixed-target scattering in \sherpa, as well as the treatment of massive partons in the interface between matrix elements and parton showers.

\subsection{Hadronisation models}
\label{sec:hadr}
Event generators aim to model physical events at the level of hadrons, which is essential to make contact with experimental measurements and determine detector responses.
While a first-principles understanding of the transition from partons to hadrons is missing, models are inspired by phenomenological results such as preconfinement \cite{Amati:1979fg,Marchesini:1980cr}, local parton-hadron duality \cite{Azimov:1984np} and string dynamics \cite{Andersson:1983jt,Andersson:1983ia}.
This has resulted in two main classes of models, the string \cite{Bengtsson:1987kr} and cluster \cite{Gottschalk:1982yt,Gottschalk:1983fm,Webber:1983if} models.
We hadronise all events with the \sherpa cluster model and alternatively with \pythia's Lund string model.
Hadron decays are modelled by the code providing the hadronisation model, i.e. by \sherpa for the cluster model and by \pythia for the Lund model.
Unless explicitly labelled as Lund, all results shown are obtained with the cluster model, which is the default in \sherpa.
In both cases, we use the default parameter values provided in \sherpa, which result from global tunes to data from various collider experiments.
The difference between the two models can serve as a measure of the associated non-perturbative uncertainty.

\section{Validation with \hera data}
\label{sec:valid}
\begin{figure}
  \includegraphics[width=0.49\textwidth]{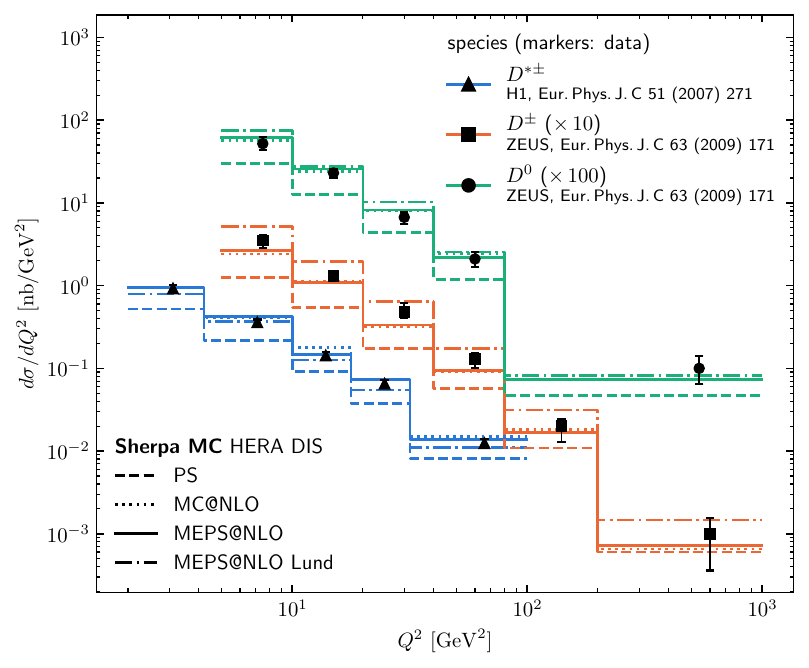}
  \caption{Production cross section of charm mesons predicted by \sherpa at
    different perturbative accuracies, compared to data from \hera experiments.
    The \MEPSatNLO prediction is also shown with hadronisation by the Lund model.
    For better visibility, the $D^\pm$ and $D^0$ cross sections are scaled by factors of 10 and 100, respectively.}
  \label{fig:hera-d0-dpm}
\end{figure}

The \sherpa framework has been extensively used in the past to describe NC DIS at \hera, see for example Ref.~\cite{Carli:2010cg}.
Early versions of \sherpa 3 were also used in a variety of recent event shape and jet analyses by the H1 Collaboration \cite{H1:2023fzk, H1:2024nde, H1:2024aze, H1:2024pvu, H1:2024mox}, usually finding satisfactory agreement with the data, and have been compared to resummed calculations for event shapes in Refs.~\cite{Knobbe:2023ehi,Knobbe:2024rci}.
The comparison to CC data from the \zeus Collaboration~\cite{ZEUS:2008arl} in \cite{Meinzinger:2025pam} completes the general validation.
Here we focus on additional data related to charm production.
In Fig.~\ref{fig:hera-d0-dpm} we show the cross section for the production of $D^0$ and $D^\pm$ mesons compared to data measured by \zeus \cite{ZEUS:2009nyc}, as well as for $D^{*\pm}$ mesons compared to data measured by H1 \cite{H1:2006phr}, in NC DIS, differential in $Q^2$.
We observe that the rate is significantly underpredicted at LO plus parton shower.
This deficiency is largely lifted when including NLO corrections.
No further improvement is observed from including higher particle multiplicities through merging.
\begin{figure}[!t]
    \centering
    \includegraphics[width=0.49\textwidth]{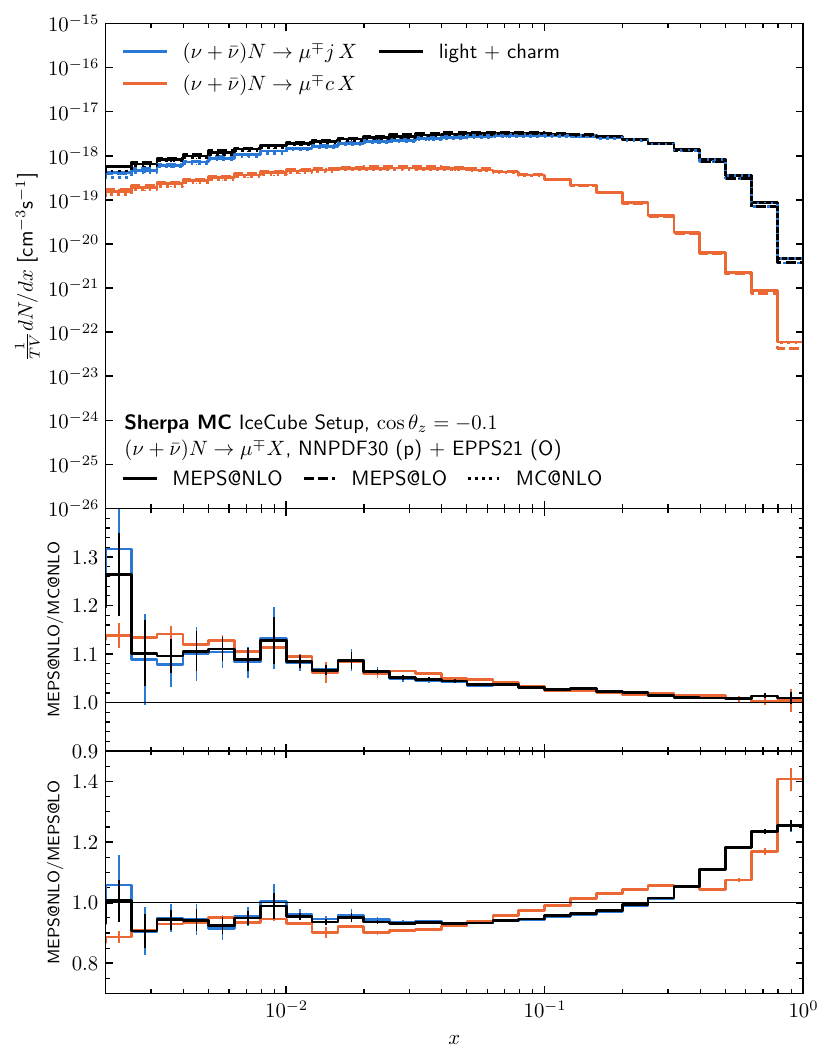}
    \caption{Number of expected events from atmospheric neutrinos and anti-neutrinos combined at $\cos\theta_z=-0.1$, per exposure time $T$ per detector volume $V$, for charm and light parton production as well as their sum, differential in Bjorken $x$. Compared are simulations at \MEPSatNLO, \MEPSatLO and \MCatNLO accuracy.}
    \label{fig:x}
\end{figure}
\begin{figure}[!t]
  \includegraphics[width=0.49\textwidth]{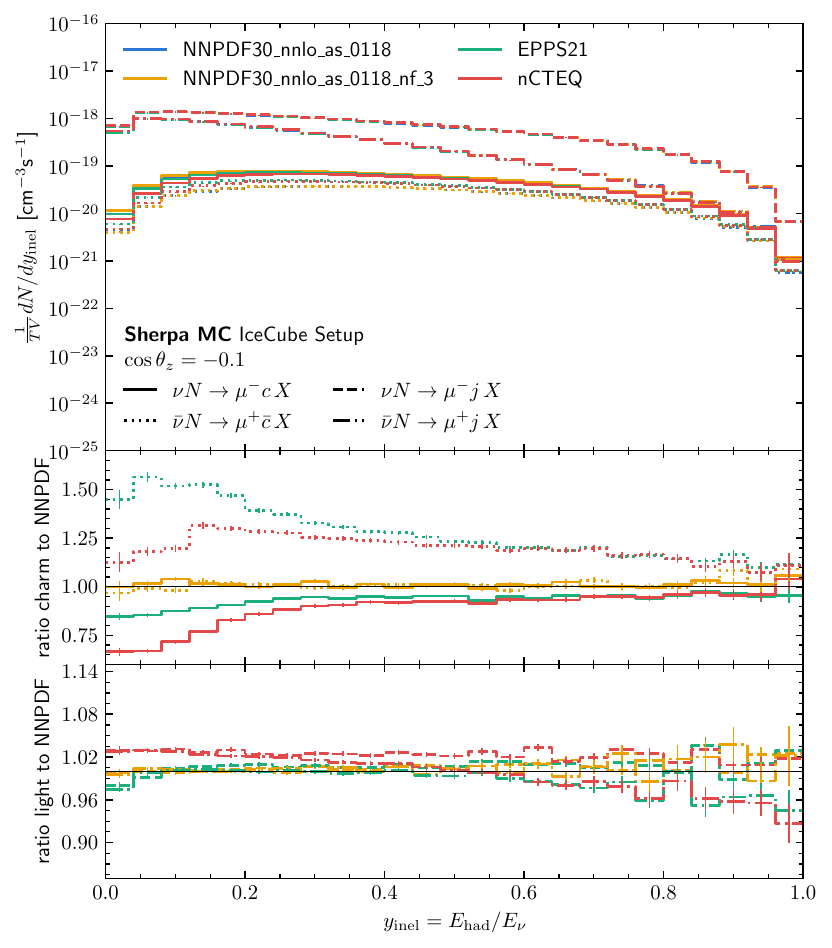}
  \caption{Number of expected events from atmospheric neutrinos and anti-neutrinos at $\cos\theta_z=-0.1$, per exposure time $T$ per detector volume $V$, for charm and light parton production, differential in inelasticity $y_{\rm inel}$. Compared are several pdf inputs (see text for details). Results are shown separately for neutrinos and anti-neutrinos.}
  \label{fig:inel}
\end{figure}
In addition to the main $ep\to ec\bar{c}$ process, we include matrix elements for $b\bar{b}$ production that can produce $D$ mesons through decays of $b$-flavoured hadrons, as well as light flavour production, with subsequent $g\to c\bar{c}$ and $g\to b\bar{b}$ splittings in the parton shower.
We find both additional processes contribute a negligible cross section in the setups shown here.
In addition to the data illustrated in Fig.~\ref{fig:hera-d0-dpm}, we have considered \hera data from measurements of charm production at different energies and using both electron and positron beams, see for example Refs.~\cite{H1:2001wps, H1:1996naa, H1:1998csb}.
We find a similar picture throughout.
NLO corrections improve the data description significantly and are able to describe all data qualitatively.
Depending on the exact analysis considered, discrepancies of the order of 10\% are still present.
In Fig.~\ref{fig:hera-d0-dpm}, we further include \MEPSatNLO predictions hadronised with the Lund model.
It produces a similar level of agreement for $D^{*\pm}$ and $D^0$ data.
For $D^\pm$ data it increases the rate by a larger factor, leading to an overestimation while the cluster model underestimates the rates.

\section{Application to \icecube}
\label{sec:icecube}
We finally turn our attention to the \icecube experiment and the production of charm hadrons through DIS of atmospheric neutrinos.
For concreteness, we focus on incoming muon neutrinos and their CC reaction, tagged by an outgoing muon with an energy of $E_\mu > 100~{\rm GeV}$.
Unless stated otherwise, we combine the processes initiated by neutrinos and anti-neutrinos, while referring to the collection just as neutrinos for brevity.
We further fix the angle for the incoming neutrino at a zenith of $\cos \theta_z = -0.1$ and report event numbers per exposure time $T$ per detector volume $V$.
Scatterings are generated with $Q^2 > 2~{\rm GeV}^2$.
Neutrino energies are required to be larger than 100~GeV.
We use a maximal energy of 50~TeV.
However, the spectrum is steeply falling, and a few TeV is the practical upper limit.
We include matrix elements with one and two final state partons through merging here.
Both multiplicities are calculated at NLO.
Note that this includes matrix elements with a third final state parton as a real correction to the two parton final state.
\subsection{Simulation at different perturbative accuracies}
\label{sec:accuracy}
As a baseline, we first consider the spectrum of events in Bjorken $x$ in Fig.~\ref{fig:x}. 
We compare samples at \MCatNLO, \MEPSatLO and \MEPSatNLO accuracy, separately for charm production and light parton production.
As expected, the total is dominated by light parton production.
Comparing the NLO samples first, the corrections when going from \MCatNLO to \MEPSatNLO are largest at small $x$, where the merged sample is enhanced relative to the \MCatNLO one.
They are of similar size for both charm and light parton production, above 10\% for $x<10^{-2}$.
The difference continues to rise at smaller $x$, where the sample becomes statistically limited, however.
The corrections are partially captured by the \MEPSatLO simulation, whose ratio to \MEPSatNLO is flat and closer to one at small $x$.
At larger $x$, \MCatNLO and \MEPSatNLO agree better with each other than the two merged samples do.
The light and charm samples show no significant differences in their dependence on the perturbative accuracy.
\subsection{Simulation using different pdf sets}
Next, we show the inelasticity distribution of the produced events.
Inelasticity is defined as the ratio between hadronic energy and energy of the incoming neutrino \cite{IceCube:2018pgc},
\begin{equation}
  y_{\rm inel} = E_{\rm had}/E_\nu~.
\end{equation}
Hadronic energy $E_{\rm had}$ here refers to the sum of the energies of all final state particles apart from the muon.
In Fig.~\ref{fig:inel} we study the dependence of the distribution on the pdf input, for all three options described above, and for the NNPDF setup using both the standard $n_f=5$ and the $n_f=3$ set.
In this case, we consider neutrinos and anti-neutrinos separately.
We perform this part of the study at \MCatNLO accuracy.
For the nuclear pdfs, only $n_f=5$ sets are available.
We do not find a significant difference between the NNPDF sets with different $n_f$ schemes.
For light parton production, all pdf sets give similar results, differing only by a few per cent.
This holds for both neutrinos and anti-neutrinos.

Charm production is affected much more strongly by switching to the nuclear pdf sets.
At LO, charm production tests the $s$ quark pdf component in the neutrino case and the $\bar{s}$ pdf in the anti-neutrino case.
Differences hence arise not only between nuclear models in general, but also reflect the different treatments of the strange and anti-strange components in the various approaches to pdf determination.
Here, a detailed investigation is beyond our scope and we simply report our findings.
We observe a significant suppression (enhancement) of events at small $y_{\rm inel}$ for neutrinos (anti-neutrinos).
In the neutrino case the effects level off at larger inelasticities and correspond to a flat offset of $5$-$7\%$.
For anti-neutrinos, they also reduce, but remain above $10\%$ until almost $y_{\rm inel} = 1$.
In this case the ratio also depends more strongly on $y_{\rm inel}$, even at large values, than for neutrinos.
The two nuclear pdf sets agree reasonably well at larger inelasticities, but differ significantly at smaller values.
\subsection{Hadronic final state composition}
\begin{figure}[!t]
  \includegraphics[width=0.49\textwidth]{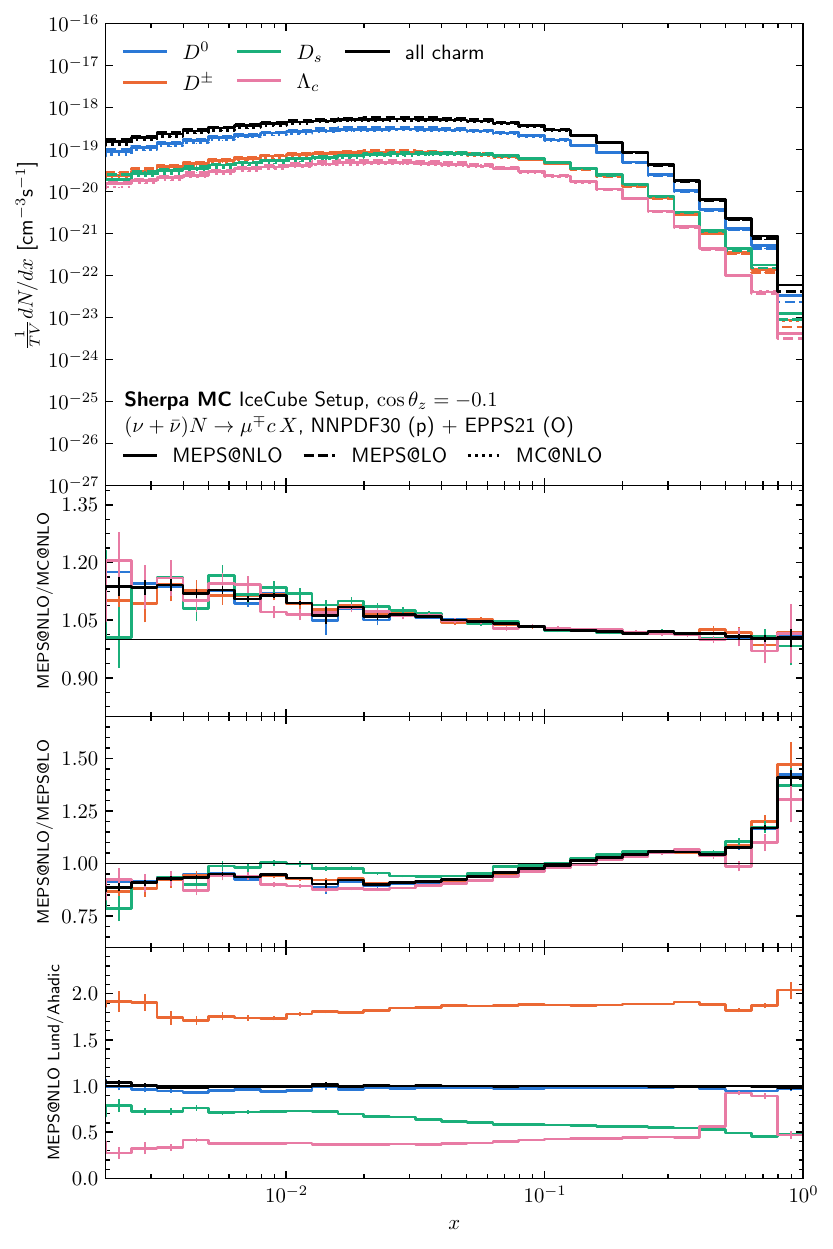}
  \caption{Number of expected events from atmospheric neutrinos and anti-neutrinos combined at $\cos\theta_z=-0.1$, per exposure time $T$ per detector volume $V$, for charm quark production, differential in Bjorken $x$, for different species of charm hadrons. The ratio panels show the ratios of \MEPSatNLO to \MCatNLO and \MEPSatLO, as well as the ratio of the two hadronisation models.}
  \label{fig:xcharm}
\end{figure}
\begin{figure*}[!t]
  \includegraphics[width=0.49\textwidth]{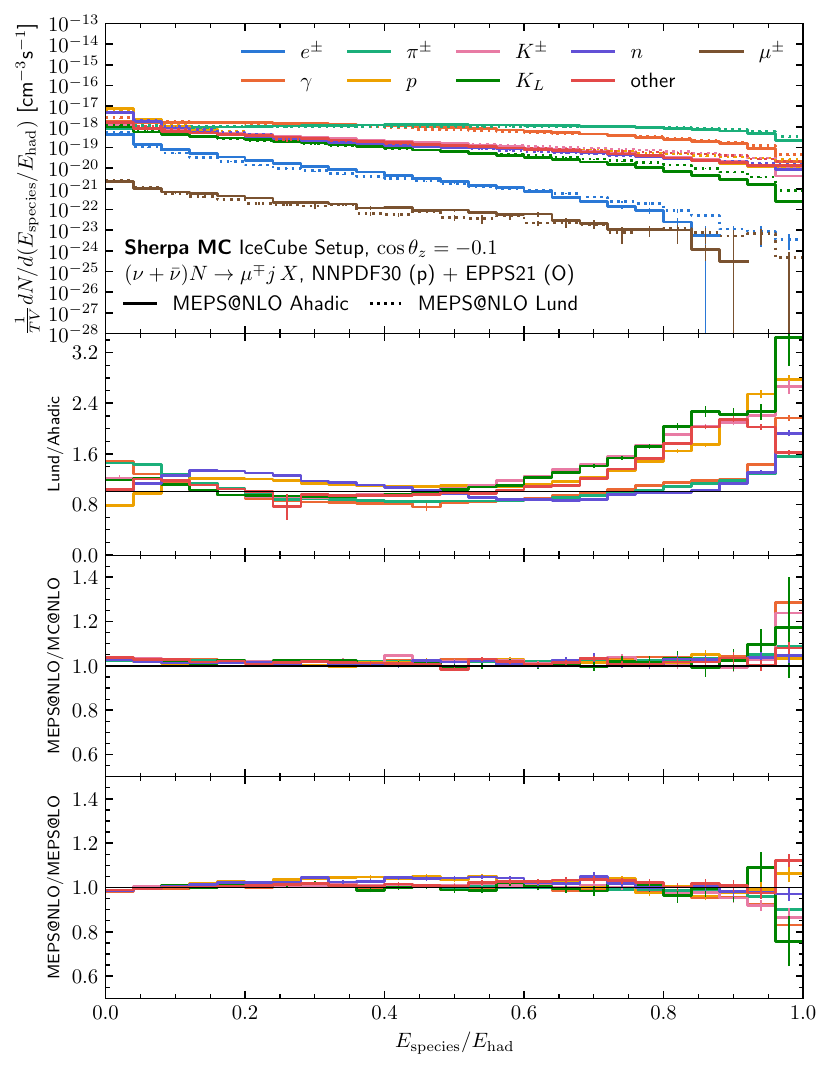}
  \includegraphics[width=0.49\textwidth]{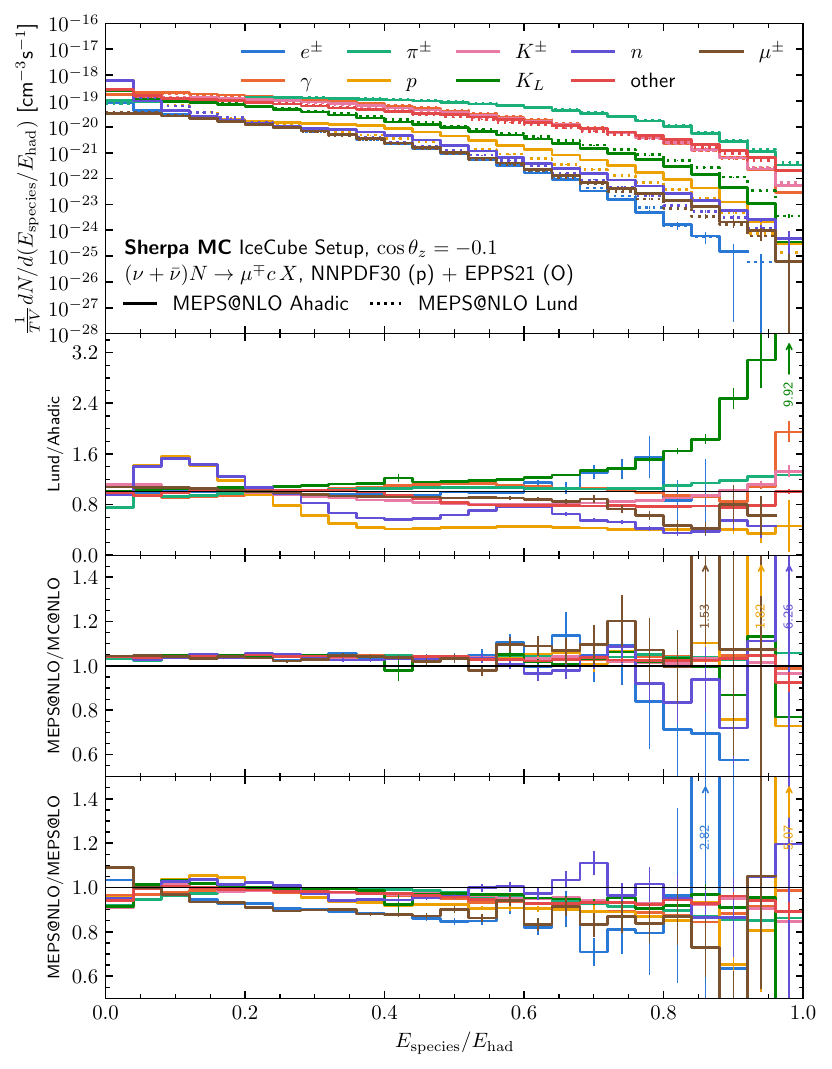}
  \caption{Number of expected events from atmospheric neutrinos and anti-neutrinos combined at $\cos\theta_z=-0.1$, per exposure time $T$ per detector volume $V$, for light parton (left) and charm quark (right) production, differential in the energy fraction carried by individual particle species. The main panels show \MEPSatNLO predictions hadronised with the cluster and Lund models. The ratio panels show the ratio of the two hadronisation models, as well as the ratios of \MEPSatNLO to \MCatNLO and \MEPSatLO for both models. Note that we exclude the muons from the ratio panels in the light parton case, due to the small rate and hence insufficient statistics. Arrows mark values outside the displayed range.}
  \label{fig:hadcomp}
\end{figure*}

Note that, in the previous subsection, we have calculated the inelasticity based on the true hadronic energy $E_{\rm had}$ produced in the Monte Carlo, and have not considered any particle-type-specific conversion to visible energy.
In this section, however, we illustrate how the final state is composed, first in terms of charm hadron species and then in terms of the energy carried by different particle species.
We return to our default configuration, \MEPSatNLO simulation with neutrino and anti-neutrino fluxes combined.
Let us first study the breakup into different species of charm hadrons.
This is illustrated for the spectrum in Bjorken $x$ in Fig.~\ref{fig:xcharm}.
We show separate distributions for $D^0$, $D^\pm$, $D_s$ and $\Lambda_c$ hadrons.
As before we show the ratio between \MEPSatNLO and either \MEPSatLO or \MCatNLO.
Each charm species follows the general trend of the combined distribution already discussed in Sec.~\ref{sec:accuracy}.
We also include the ratio between results from hadronising with the two different models.
The Lund and cluster models agree on the distribution of $D^0$ hadrons, while $\Lambda_c$ and $D_s$ are suppressed by a factor of $\approx 2$ in the Lund model, and $D^\pm$ is enhanced by a similar factor.
In practice, however, a detector records the light produced by the decay products of those hadrons.
For them, we record the energy of each particle species relative to the overall hadronic energy $E_{\rm had}$ released in the scattering.
The energy of the tagged muon is excluded from the final state.
The recorded muons here are muons from hadron decays.
We consider any particle with a lifetime $c\tau > 10~{\rm mm}$ as stable.
This means that the produced charm hadrons are treated as unstable, producing a number of lighter hadrons as well as leptons and photons.
Any stable particle under this definition that is not listed explicitly is collected in the ``other'' category.
Note in particular that this does not include any charm or bottom hadrons, which are all unstable under this definition.
It also implies that all $\pi^0$ are decayed and appear as two photons instead.
The resulting energy spectra are shown in Fig.~\ref{fig:hadcomp} for light parton production and for charm production.
We present merged distributions at \MEPSatNLO accuracy, with hadronisation by both the default cluster model and the Lund string model. 
For reference we also include ratios to the corresponding \MCatNLO and \MEPSatLO results.
Corrections are generally small, and the ratio of \MEPSatNLO to both \MCatNLO and \MEPSatLO stays consistent, within their statistics, with relatively flat corrections of at most around 10\%.
The dependence on the hadronisation model is larger.
In particular, the Lund model in our setup tends to produce significantly softer neutrons and protons, while they are more energetic in our cluster model samples.
This is most pronounced in the charm production channel, for both neutrons and protons, but also holds for neutrons in the light parton channel, although the observation is less conclusive for protons.
At larger energy fractions, the model dependence is the strongest.
The predictions from the two models differ by factors of 2 and more for several hadron species there.

\section{Summary and conclusions}
\label{sec:summary}
We have presented a study on DIS induced by atmospheric neutrinos in the \icecube detector, with state-of-the-art tools originally developed for predictions at collider experiments like the LHC.
Using the \sherpa event generator, we have simulated neutrino and anti-neutrino induced scattering producing muons and both light partons and charm quarks at NLO accuracy, with the charm quarks consistently treated as massive particles throughout the calculation.
Using \sherpa's merging technology, we presented results combining matrix elements with up to two final state partons at NLO (\MEPSatNLO).
We extended the validation of \sherpa in DIS with charm-specific data from \hera.

The (un-)availability of data on charm production in the CC process, especially in automated, public tools like \rivet, is limiting the validation here.
We found that merging induces sizeable effects at small $x$ that are not well replicated by an NLO accurate simulation.
They are qualitatively reproduced in a \MEPSatLO sample, which however falls short at large $x$, where \MEPSatNLO and \MCatNLO agree.
We studied three different setups combining free proton pdfs and nuclear pdf sets to model the oxygen nucleus and ultimately water molecules.
For light parton production, all approaches produced similar results.
For charm production, we found significant differences in the inelasticity spectra between the different pdf sets.
It would be of interest to disentangle genuine nuclear effects from the treatment of strange quarks in the various approaches better.

We appreciate that the modelling of nuclear effects could be refined in our simulation.
Fo example, we do not take into account any nuclear effects beyond what is effectively included in the nuclear pdf sets.
These effects, however, demand a more dedicated follow-up study necessitating the inclusion of additional tools beyond \sherpa. 
In particular, future studies should include rescattering effects and a non-trivial treatment of nuclear remnants, to arrive at a complete picture of the full final state produced in the collisions.

Ignoring such effects we studied the production of charm hadrons, and the energy fraction contained in different stable particle species.
The results show a strong dependence on the used hadronisation model, exemplified by contrasting results from \sherpa's cluster model with those from \pythia's Lund string model.
We find that the inclusive production rates for different charm hadron species can differ by factors of up to 2.
This also impacts on energy fractions, where the two models differ significantly, especially at low energies, and especially for charm production.
In both processes, large differences arise also at large energy fractions.
No significant change in the energy distribution is observed between simulations with merging at LO and NLO, or with matching, indicating that the perturbative accuracy is not a limiting factor for this.
This motivates dedicated hadronisation studies in DIS, in particular of the production of charm hadrons.
It also calls for dedicated low-energy tunes of \sherpa.
Based on such tunes, the simulation should then also be run with a non-diagonal CKM matrix and integrated over the relevant range of zenith angles.
Further, measurements that rely on an accurate modelling of the final state composition in neutrino scattering in ice or water should include systematics related to different hadronisation models.

\section*{Acknowledgements}

F.K.\ gratefully acknowledges support by STFC under grant agreement ST/P006744/1.

\section*{Declaration of generative AI and AI-assisted technologies in the manuscript preparation process}
During the preparation of this work the authors used Claude Opus 5.5 and Fable 5.2 to aid literature searches, coding tasks and monitor Monte Carlo campaigns. After using these tools, the authors reviewed and edited the content as needed and take full responsibility for the content of the published article.



\biboptions{numbers,square,compress}
\bibliographystyle{elsarticle-num} 
\bibliography{main}






\end{document}